\documentclass[11pt,reprint]{revtex4-2}
\usepackage{graphicx}
\usepackage{amsmath,bm}
\usepackage{hyperref}
\usepackage{xcolor}
\usepackage{soul,color}
\usepackage[capitalize]{cleveref}
\renewcommand{\arraystretch}{1.5}
\newcommand*\diff{\mathop{}\!\mathrm{d}}

\newcommand{\nn}{\nonumber\\}

\usepackage{cancel}

\begin{document}

\title{Electrostatic correlations in electrolytes: Models and approximations}

\author{David Fertig}
\email{david.fertig@nmbu.no}
\affiliation{Institute of Physics, Norwegian University of Life Sciences, \AA s, Norway}
\date{\today}

\begin{abstract}
Electrostatic correlations influence the structure, thermodynamics, and response of electrolytes and charged interfaces, yet the term is used for distinct concepts: Coulomb interactions themselves, statistical correlations between ions, and contributions that mean-field Poisson--Boltzmann theory omits.
In this perspective, I discuss how these meanings appear in Debye--Hückel theory, statistical field theory, extensions of Poisson--Boltzmann theory, density functional theory, and particle simulations.
Debye--Hückel theory illustrates the distinction between linearized mean-field screening and the leading correlation contribution to bulk thermodynamics, while modified mean-field models demonstrate that oscillatory screening can be predicted using a wide variety of approaches, so agreement with density profiles alone does not identify which correlations a model captures.
I also discuss the electrochemical potential and its decomposition as well as the connection of the excess chemical potential to the structure of the electrolyte.
I distinguish modifications of the physical model from the statistical approximation used to solve it, using the equilibrium hierarchy of distribution functions, and show that for a specified model, state, and ideal reference, the intrinsic excess chemical potential is fixed, while its decomposition depends on the chosen reference.
Exact screening constraints and mechanical consistency conditions provide further tests beyond density profiles.
\end{abstract}

\maketitle

\section{Introduction}

What are correlations? If we open Theory of Simple Liquids by Hansen and McDonald~\cite{hansen2013theory}, we find that a joint distribution, for example, the two-particle density distribution $\rho^{(2)}(\mathbf{r}_1,\mathbf{r}_2)$ does not always factorize into independent single-particle distributions, $\rho^{(2)}(\mathbf{r}_1,\mathbf{r}_2)\neq \rho^{(1)}(\mathbf{r}_1)\rho^{(1)}(\mathbf{r}_2)$.
In a system of interacting particles, the location of one particle influences the configurations of all other particles, leading to correlations in their spatial configurations.
These correlations are commonly quantified through distribution functions, such as the pair correlation function $g(\mathbf{r}_1,\mathbf{r}_2)$, which measures deviations from the ideal-gas limit where particles are statistically independent [for a homogeneous liquid, at large separations $g(\mathbf{r}_1,\mathbf{r}_2)\to1$], and $\rho^{(2)}(\mathbf{r}_1,\mathbf{r}_2)= \rho^{(1)}(\mathbf{r}_1)\rho^{(1)}(\mathbf{r}_2)g(\mathbf{r}_1,\mathbf{r}_2)$.

One can also assess correlations in a system by calculating its partition function.
Without an external field, the configurational integral of an ideal gas is $V^N$, where $V$ is the system's volume and $N$ the number of particles.
Interparticle interactions modify the configurational integral and generally generate pair and higher-order correlations. These are described by the \(n\)-particle distribution functions \(g^{(n)}(\mathbf r_1,\ldots,\mathbf r_n)\), where $n$ denotes the number of particles involved~\cite{hansen2013theory}.
However, evaluating the corresponding high-dimensional configurational integral is generally extremely difficult, and there are no universal formulas to predict $g^{(n)}$ for arbitrary pair potentials and fluid densities.
Therefore, practical theories usually quantify correlations through effective fields using a mean-field approximation, response functions, or free energy contributions rather than by direct evaluation of the full configurational integral.
For example, mean-field theories approximate an interacting many-particle system by replacing the fluctuating microscopic field with a self-consistent average field.
Particle-particle interactions enter through this average field, while fluctuations about it and their associated correlations are not treated explicitly. 

In model systems, correlations may arise from excluded volume effects or from attractive and repulsive interactions of energetic origin, such as Coulomb forces.
In this study, I focus on electrolytes, where ions are dispersed in a dielectric medium and the ions interact via the Coulomb interaction; and therefore on electrostatic correlations.
In studies of electrolytes, the term electrostatic correlations is commonly used in at least three related senses: (i) loosely, to refer to electrostatic interactions themselves, (ii) the static correlations between ions arising from Coulomb interactions~\footnote{In this study, I restrict the discussion to static equilibrium correlations in particle configurations.}, and (iii) the contributions to thermodynamic quantities and electrostatic phenomena that cannot be captured by mean-field Poisson–Boltzmann (PB) theory.
Ions of opposite charge tend to be found near one another, while ions of the same charge tend to avoid one another.
In a homogeneous conducting electrolyte, each ion is surrounded by an ionic atmosphere whose integrated excess charge compensates the charge of the central ion.
Stronger Coulomb coupling can alter the spatial organization of this ionic atmosphere, leading to more pronounced local ordering and phenomena that a mean-field theory does not capture.
Usage (iii) can become misleading when departures from PB are treated as a model-independent measure.
These correlations can be described, for example, with the help of classical density functional theory (DFT) and the direct correlation function $c^{(i)}(\mathbf{r}_1,\dots,\mathbf{r}_i)$, where $i$ is the order of the correlation function.
I discuss the direct correlation function in~\cref{sec:elchempot}.

Electrostatic correlations generally become stronger when the electrolyte contains multivalent ions, i.e. the Coulomb interactions are stronger between ions.
In batteries and supercapacitors, dense electrolytes and confined ionic liquids are often used to achieve high charge densities and, in some cases, high power densities~\cite{miao_ef_2021}.
Models of energy storage in the electrical double layer that treat macroions and electrolytes together and include image-charge effects have also been developed.~\cite{macroion_jml_2024}
In such systems, strong electrostatic ion–ion interactions can significantly affect the electrochemical response.
Experimental observations also showed the effect of strong electrostatic interactions: multivalent ions cause local charge inversion and alter the nanopore transport and selectivity~\cite{he_jacs_2009}.
Surface-force and streaming-current measurements provide experimental evidence for charge inversion, in which the accumulated ionic charge overcompensates the surface charge~\cite{besteman_prl_2004,vanderheyden_prl_2006}.
Ions also have a finite size, and, depending on the resolution of the model, correlations related to size can become important at high local packing fractions, which arise from high bulk concentrations or from interfacial ion accumulation under strong polarization.
This can become important in highly soluble salts such as sodium perchlorate~\cite{bu_jmca_2019} or in ionic liquids~\cite{venacio_ea_2025}.
Concentrated electrolyte systems are of particular interest in electrochemical applications, including water-in-salt electrolytes~\cite{mceldrew_jpcl_2018,mceldrew_jes_2021,berlinger_pnas_2024}.
In such systems, the unusual local structure of the electrolyte and the presence of both strong electrostatic and finite-size correlations can lead to significant deviations from dilute-solution theories~\cite{berlinger_pnas_2024}.

In the following, I outline several theoretical approaches, ranging from Debye--Hückel theory to density-functional, field-theoretic, and simulation-based descriptions, and examine how each framework incorporates correlations.
In \cref{sec:DHFT}, I discuss the work of Debye and Hückel and its connection to statistical field-theory.
In \cref{sec:bPB}, I show different approaches that modify the Poisson--Boltzmann equation as well as discuss molecular simulations.
In \cref{sec:elchempot}, I decompose the electrochemical potential and show which terms are related to correlations and the direct correlation function, and I conclude the study in \cref{sec:concl}.

\section{Debye--Hückel and field theory}\label{sec:DHFT}

A foundational theoretical description of electrostatic correlations in electrolytes was provided by Debye and Hückel~\cite{debye_pz1_1923}.
They described the ionic atmosphere surrounding a charged particle by determining the average electrostatic potential in the presence of that particle.
In modern terminology, this potential follows from the linearized PB equation.
The conditional nature of this description is important: a homogeneous, electroneutral electrolyte has no average electric field, but the presence of a tagged ion produces a nonuniform surrounding charge distribution.

For ions in a uniform dielectric medium with permittivity $\varepsilon=\varepsilon_0\varepsilon_{\mathrm r}$, the characteristic screening length is the Debye length $\kappa^{-1}$, where
\begin{align}
    \kappa^2=\frac{e^2}{\varepsilon kT}\sum_i \rho_{0,i}z_i^2.
\end{align}
Here, $e$ is the elementary charge, $k$ is Boltzmann's constant, $T$ is temperature, and $\rho_{0,i}$ and $z_i$ are the bulk number density and valence of species $i$.
Away from the tagged ion ($r>0$), the linearized PB equation reads
\begin{align}\label{eq:PB}
    \nabla^2\psi=\kappa^2\psi.
\end{align}
The potential surrounding an ion of species $j$ is then
\begin{align}
    \psi_j^{\mathrm{DH}}(r)=\frac{z_j e}{4\pi\varepsilon r}\exp(-\kappa r).
\end{align}
Thus, $\kappa^{-1}$ determines the exponential decay length of the screened Coulomb potential in the dilute regime.

The ionic atmosphere also gives a description of weak pair correlations.
In the Debye--Hückel limit,
\begin{align}
    h_{ij}^{\mathrm{DH}}(r)\equiv g_{ij}(r)-1\simeq-\frac{z_i z_j e^2}{4\pi\varepsilon kTr}
    \exp(-\kappa r),
\end{align}
where $h_{ij}$ is the total correlation function.
This expression describes the depletion of like-charged ions and the enrichment of oppositely charged ions around a tagged particle.
Its applicability requires weak electrostatic coupling on the relevant length scales.

The Stillinger--Lovett sum rules~\cite{sl1,sl2} constrain the pair correlations of a homogeneous conducting electrolyte.
The first requires the ionic atmosphere around a tagged ion of charge $z_j e$ to carry a net excess charge of $-z_j e$.
The second fixes the long-wavelength behavior of the charge–charge structure factor.
When normalized to unity at large wave number $q$, it obeys $S_{ZZ}(q)\sim q^2/\kappa^2$ as $q\to0$.
The point-ion Debye--Hückel pair function given above satisfies both conditions, illustrating how an approximate theory can reproduce exact screening constraints.
For inhomogeneous electrolytes, Budkov~\cite{budkov_jcp_2026} derived an identity that relates charge-density correlations to the electrostatic-field propagator and yields constraints on higher-order charge correlations through functional differentiation.

These constraints can also be used as a test of the pair correlations of a given theory. In terms of the total correlation functions, the first rule reads $\sum_j\rho_{0,j}z_j\int h_{ij}\,\mathrm{d}\mathbf r=-z_i$, and the second reads $\sum_{ij}\rho_{0,i}\rho_{0,j}z_iz_j\int r^2h_{ij}\,\mathrm{d}\mathbf r=-6\varepsilon kT/e^2$.
A theory that provides $h_{ij}$ or $S_{ZZ}(q)$ can be checked against both rules directly, and doing so probes two-body structure, which a comparison of one-body density profiles does not.
Whether the pair structure implied by a given theory satisfies these rules has to be checked model by model.
Satisfying them is necessary but not sufficient: it does not guarantee accuracy at all length scales.

Debye and Hückel also obtained the leading electrostatic corrections to the thermodynamics of a dilute electrolyte.
For a system with constant relative permittivity, the contributions to the Helmholtz free energy and osmotic pressure are
\begin{align}
    \frac{F_{\mathrm{corr}}^{\mathrm{DH}}}{V}
    &=
    -\frac{kT\kappa^3}{12\pi},
    &
    P_{\mathrm{corr}}^{\mathrm{DH}}
    &=
    -\frac{kT\kappa^3}{24\pi}.
\end{align}
The screened potential follows from linearized mean-field response around a tagged ion, whereas these bulk thermodynamic terms are correlation corrections relative to the homogeneous PB mean-field state.
Consequently, the mean-field character of the potential equation should be distinguished from the treatment of correlations in the free energy.
An interfacial counterpart of this Debye--H\"{u}ckel correction was developed by Budkov et al.~\cite{budkov_st_jcp_2024}, who calculated the surface tension of an aqueous electrolyte in contact with a low-permittivity medium from the interfacial stress.
At low salt concentrations, their expression recovers the Onsager--Samaras limiting law, which originates from the repulsion of ions by their image charges at the dielectric discontinuity.

Statistical field theory makes the separation of correlations explicit~\cite{netz_el_1999}.
The electrolyte partition function can be expressed as a functional integral over an auxiliary electrostatic field.
The saddle-point approximation in Ref.~\cite{netz_el_1999} yields the PB equation and its mean electrostatic potential.
Expanding the action to quadratic order around this saddle point gives a fluctuation theory.
Integrating these fluctuations produces the one-loop correction to the free energy, which, in a homogeneous dilute electrolyte, reproduces the Debye--Hückel term proportional to $-\kappa^3$.
Higher-order particle distributions can also be constructed from the screened pair kernel~\cite{netz_el_1999}.

Other field-theoretic approximations reorganize the treatment of fluctuations.
For example, Wang~\cite{wang_pre_2010} developed a Gaussian-renormalized description that incorporates ionic self-energies and Born solvation contributions using finite charge distributions.
Such self-consistent Gaussian approaches differ from evaluating a single perturbative correction around the PB saddle point.
Field theory provides a systematic organization of these mean-field and fluctuation contributions.

The saddle-point and one-loop descriptions above constitute an expansion about the weak-coupling limit.
For a counterion-only system at a uniformly charged plane, the strength of electrostatic coupling can be quantified by the coupling parameter $\Xi=2\pi z^3\ell_{\mathrm B}^2\sigma_{\mathrm s}$, 
where $\ell_{\mathrm B}=e^2/(4\pi\varepsilon kT)$ is the Bjerrum length, $z$ is the counterion valence, and $\sigma_{\mathrm s}$ is the magnitude of the surface charge density in units $e$.
For $\Xi\ll1$, PB theory and the perturbative corrections to it provide a systematic weak-coupling description.
For $\Xi\gg1$, as for multivalent counterions at highly charged surfaces, the strong-coupling theory of Netz~\cite{netz_epje_2001} is formulated as an expansion in $1/\Xi$ around the single-particle limit.
In this regime, counterions are strongly correlated, and phenomena such as counterion-mediated attraction between like-charged surfaces can occur.
The strong-coupling regime is generally not reached by simply adding a few higher-order terms to the weak-coupling expansion.

At electrode--electrolyte interfaces, field-theoretic descriptions can additionally incorporate correlations between ions and the polarization charge they induce in a metal.
Bruch et al.~\cite{bruch_prx_2026} explicitly included ion--image-charge correlations and developed a clover approximation that resums a selected family of contributions to all orders.
For dilute electrolytes and weakly charged interfaces near the potential of zero charge, this treatment improved agreement with experimental differential capacitances across several electrode materials and solvents compared with mean-field Gouy--Chapman--Stern theory.
This example illustrates how interfacial correlation effects can require a treatment distinct from the bulk ionic atmosphere described by Debye--Hückel theory.

Several theories have treated ionic correlations and interfacial polarization at planar boundaries~\cite{imagecharge_pnas_2013,imagecharge_jpcl_2011,imagecharge_molphys_2007}. Hennequin et al.~\cite{hennequin_pre_2021} treated dielectric exclusion in a spherical nanopore using a variational theory.
For a curved metal electrode, a related question is how curvature affects the ion--image-charge contribution to differential capacitance at fixed electrolyte composition.
 
\section{Beyond the PB equation}\label{sec:bPB}
In comparing extensions of PB theory, I distinguish the interactions and degrees of freedom specified by the model from the approximation used to calculate its equilibrium properties.
 
Standard PB theory describes point ions in a dielectric continuum and treats their electrostatic interactions at mean-field level.
In their extensive analysis of PB theory and its applicability, Herrero and Joly~\cite{herrero_pf_2024} discussed how its validity depends on surface charge density, electrolyte concentration, and ionic valence through electrostatic coupling and ion packing.
PB theory often gives a useful qualitative picture at low concentrations and moderate surface charge, but it can fail quantitatively and, in strongly correlated regimes, even qualitatively when compared with particle simulations~\cite{fertig_jpcc_2019,fertig_pccp_2020}.
Fertig et al.~\cite{fertig_pccp_2020} investigated steady-state ion transport through bipolar nanopores using Poisson--Nernst--Planck (PNP) theory and the Nernst--Planck equation coupled to local equilibrium Monte Carlo (NP+LEMC).
For the investigated 3:1 electrolytes, the methods were in qualitative agreement up to moderate surface charge densities ($\sim 0.08\,\mathrm{C\,m^{-2}}$), whereas at larger surface charges, NP+LEMC produced trends associated with strong ion-ion interactions that were absent from PNP.
This crossover concerns the investigated systems rather than a universal surface-charge threshold.
Greberg and Kjellander showed that ion-size asymmetry can make the integrated diffuse-layer charge exceed the surface charge, even in a monovalent electrolyte~\cite{greberg_jcp_1998}.
 
I first consider mean-field models that modify the electrostatic energy functional or the ionic charge distribution.
A widely applied theory that incorporates electrostatic correlation effects phenomenologically is the Bazant--Storey--Kornyshev (BSK) theory~\cite{bazant_prl_2011,storey_pre_2012}.
The BSK theory introduces a length parameter $\ell_{\mathrm c}$ into the electrostatic free-energy functional, leading to a modified Poisson equation.
Together with the Boltzmann distribution of ions, for a 1:1 electrolyte, the BSK equation is
\begin{align}\label{eq:BSK}
    \nabla^2\psi-\ell_{\mathrm c}^2\nabla^4\psi
    =
    \frac{2\rho_0e}{\varepsilon}
    \sinh\left(\frac{e\psi}{kT}\right),
\end{align}
where $\rho_0$ is the bulk number density of each ionic species.
The parameter $\ell_{\mathrm c}$ prescribes the strength and spatial scale of the phenomenological electrostatic correction.
It is an input to the functional, commonly estimated or fitted, rather than a microscopic correlation length calculated self-consistently within the framework of the theory.
When the BSK equation is used as an effective description of a point-charge primitive-model electrolyte, the potential $\psi$ entering the Boltzmann distribution needs to be distinguished from the ordinary electrostatic potential $\Phi$ generated by the average charge density.
In a region of uniform permittivity without fixed charges, the latter satisfies the ordinary Poisson equation, $-\varepsilon\nabla^2\Phi=\rho_{\mathrm c}$, where $\rho_{\mathrm c}$ is the charge density.
The effective potential of the BSK theory entering the ionic Boltzmann distributions incorporates the phenomenological electrostatic correction, whereas the ordinary electrostatic potential remains related to the average charge density through Poisson's equation.
 
In the BSK theory~\cite{bazant_prl_2011}, a term proportional to $\ell_{\mathrm c}^{\,2}(\nabla^2\psi)^2$ in the coarse-grained electrostatic free energy represents the effect of short-range electrostatic correlations. 
Variation with respect to the potential gives the BSK equation.
The original BSK model~\cite{bazant_prl_2011} for ionic liquids combines this electrostatic term with a lattice-gas entropy to describe overscreening and crowding.
Lattice-gas descriptions of steric effects in electrolytes are, for example, discussed by Borukhov et al.~\cite{borukhov_prl_1997}.
Overscreening occurs when the net ionic charge in the first layer overcompensates the surface charge.
PB theory does not reproduce this effect.
 
Overscreening is not unique to BSK: it can also occur in mean-field models in which ionic charge is distributed over a finite spatial region~\cite{frydel_jcp_2013,frydel_jcp_2016,adar_pre_2019,fong_jcp_2026}.
The charges interact through the ordinary Coulomb kernel.
When two ionic charge distributions overlap, the interaction energy between their centers differs from that of two point charges at the same separation.
It is this modified interaction that is treated at mean-field level.
Fong and Wang~\cite{fong_jcp_2026} also showed that, in the absence of external charge, the BSK description emerges as a long-wavelength approximation to a spread-charge model.
At charged interfaces, however, the correspondence also depends on how the external charge couples to the electrolyte.
In the spread-charge model, bulk screening governs the approach of the differential capacitance to its large electrode separation limit~\cite{fong_jcp_2026}.
Oscillatory charge correlations have also been obtained in generalized Debye--H\"uckel theory~\cite{lee_el_1997}.
To test the mean-field approximation for spread charges, one can compare its ion-center pair distributions $g_{ij}(r)$ with simulations using the same pair interactions.
Comparison with a point-charge primitive model asks whether the predicted structure carries over to a different microscopic model.
In a different approach, Gupta et al.~\cite{gupta_prl_2020} incorporated the distance of closest approach between ion centers into a modified PB description to describe overscreening, retaining point-charge interactions at larger separations.
Their model predicted ionic layering and overcharging at a charged surface, with the onset of layering depending on ion size, valence, and concentration.
 
A different class of model modifications concerns the solvent and the dielectric response.
In its usual formulation, the solvent is represented implicitly through the constant permittivity $\varepsilon_0\varepsilon_{\mathrm r}$.
Abrashkin et al.~\cite{abrashkin_prl_2007} instead represented solvent molecules as dipoles and derived the dipolar PB equation at the mean-field level using field theory.
The resulting nonlinear solvent polarization can be expressed through a spatially varying, field-dependent effective permittivity.
Linearizing the dipolar response, while retaining the nonlinear Boltzmann response of the ions, recovers the usual PB equation with an effective permittivity determined by the solvent dipole moment and number density.
Ionic polarizability can also be incorporated into a mean-field extension of PB theory, as illustrated by Ben-Yaakov et al.~\cite{benyaakov_jpcm_2009}.
Other descriptions account for concentration- and field-dependent dielectric response~\cite{landstorfer_ea_2022}, or for Born solvation energies and dielectric exclusion in confined electrolytes~\cite{hennequin_pre_2021}.
Ion-specific differences in solvation free energy also influence ion transfer across liquid–liquid interfaces~\cite{liqliq_acscs_2016}.
Quadrupolar solvent response can also generate a fourth-order electrostatic equation~\cite{slavchov_jcp_2014}, which has the same mathematical form as the BSK equation with a quadrupolar length replacing $\ell_c$.
Additionally, Ref.~\cite{slavchov_jcp_2014} uses different boundary conditions.
This illustrates that similar differential equations can arise from different microscopic physical mechanisms.
The dipolar PB construction illustrates a change in solvent representation at mean-field level. In the spherical-pore treatment of Hennequin et al.~\cite{hennequin_pre_2021}, a variational approximation also enters the calculation of ionic self-energies.

Mazur et al. developed a modified mean-field description of the electric double layer that includes finite ionic sizes, solvent polarization, specific adsorption, partial charge transfer, and ion--electrode interactions~\cite{mazur_cpc_2024,mazur_ea_2026a}, and described the dependence of the differential capacitance of silver on the crystallographic face in aqueous NaF using quantum-chemical input~\cite{mazur_ea_2026b}.
Such results show that a mean-field model can reproduce complicated electrochemical behavior when the microscopic interactions are described with sufficient care.
As with the spread-charge models above, however, agreement with a measured capacitance does not imply that many-particle correlations are explicitly accounted for.
 
Explicit-solvent simulations sample correlations without a mean-field approximation, but their accuracy then depends on the interaction model.
The representation of the solvent also matters when assessing  molecular dynamics (MD) simulations.
For aqueous CaCl$_2$, Shabbir et al.~\cite{shabbir_jml_2025} demonstrated the importance of balancing ion--ion and ion--water interactions when evaluating structural and transport properties.
Fixed-charge water models allow molecular reorientation and therefore include orientational polarization, but do not explicitly include induced electronic polarization.
The accuracy of the sampled correlations consequently depends on the interaction model as well as the quality of the sampling.
Limitations of that model should be distinguished from limitations of the mean-field approximation: adding polarizable degrees of freedom changes the physical content of a model, while treating fluctuations changes its statistical description.
 
Primitive-model MC simulations provide a benchmark for how accurately a continuum approximation represents electrostatics and excluded volume at a charged wall.
De Souza and Bazant~\cite{desouza_jpcc_2020} derived a boundary condition from mechanical equilibrium for the solution of the BSK equation and obtained improved agreement with planar-wall MC results~\cite{valisko_aip_2018}.
However, Ref.~\cite{desouza_jpcc_2020} did not calculate the voltage drop over the Stern layer and only investigated one ion size for their finite-size electrolyte benchmark.
Nekoubin et al.~\cite{nekoubin_arxiv_2026} examined a BSK--Boltzmann description with a Stern layer (BSKB--Stern model) for cylindrical nanopores over a wide range of ionic sizes, valences, concentrations, and surface charges.
In the MC simulations, the hard-sphere diameters determine both ion–ion exclusion and the closest approach of an ion to the pore wall.
In the BSKB--Stern model, the Stern layer accounts for the closest approach to the wall, while the mobile ions obey Boltzmann distributions.
The correlation length was fitted separately at each state point.
At low surface charge, the BSKB--Stern model missed the near-wall depletion of ions seen in MC for multivalent, valence-asymmetric electrolytes such as 3:1 salts.
Here drying denotes depletion of the ionic fluid in an implicit-solvent model~\cite{henderson_jec_1979}.
Depending on the state point, the model reproduced the first ionic layer or features of the oscillatory charge-density profile, but it did not consistently reproduce both quantitatively.
For the investigated 2:1 and 3:1 electrolytes, the fitted BSKB–Stern model generally improved agreement with MC profiles relative to PB–Stern.
These comparisons motivate testing residual chemical potentials and structural correlations alongside density profiles, using the same microscopic model and thermodynamic reference.

Mechanical equilibrium provides a further consistency test of an approximate theory.
In the thermomechanical approach, the free-energy functional determines the stress tensor of an inhomogeneous fluid, and a variational field-theoretical formulation allows the contribution of electrostatic fluctuations to the stress tensor to be calculated~\cite{brandyshev_jcp_2023,budkov_jcp_2023,budkov_jsm_2024}.
Applications include, for example, the surface tension of aqueous electrolytes~\cite{budkov_st_jcp_2024}.
 
Finally, further approaches connect electrostatic response to charge--charge correlation functions~\cite{adar_pre_2019,dinpajooh_jcp_2024}.
Becker et al.~\cite{becker_prl_2025} combined molecular simulations with a nonlocal field-theoretic treatment of the dielectric response of aqueous electrolytes.
A recent review by Goodwin~\cite{goodwin_coe_2026} discusses contemporary approaches to modeling concentrated and strongly interacting electrolytes.

\section{The electrochemical potential}\label{sec:elchempot}
\Cref{sec:bPB} showed that extensions of mean-field theory can reproduce some interfacial phenomena absent from PB theory.
Distinguishing such extensions from corrections to the mean-field approximation requires a clearly specified reference.
In this section, I therefore start from the grand-potential functional, state which contributions are intrinsic to the electrolyte and which are external, and show which parts of the resulting chemical potential depend on convention and which are fixed by the microscopic model.
I then connect these terms to the equilibrium Bogoliubov--Born--Green--Kirkwood--Yvon (BBGKY) hierarchy and to the direct correlation functions.

Simply put, the free energy of an electrolyte can be split into an ideal part, which counts how ions are spread out in space, and an excess part, which accounts for the interactions between ions.
The excess part contains a contribution from the average electrostatic field, a contribution from the finite size of the ions, and a remainder that describes how ions arrange themselves around one another beyond that average.
Because these contributions are defined relative to chosen references, the size of the remainder depends on how the split is made, whereas their sum is fixed by the model.
The section makes this precise and shows how the remainder is linked to the pair structure of the electrolyte.

I consider the primitive model: ions with pair potentials $u_{ij}=u_{ij}^{\mathrm{HS}}+u_{ij}^{\mathrm{C}}$ in a uniform dielectric with absolute permittivity $\varepsilon$, where $u_{ij}^{\mathrm{C}}(\mathbf r,\mathbf r')=z_iz_je^2/(4\pi\varepsilon|\mathbf r-\mathbf r'|)$.
At temperature $T$ and reservoir electrochemical potentials $\mu_{i,\mathrm{EC}}$, the classical DFT grand-potential functional takes the form~\cite{evans_intrinsic_dft_1979,cats_jcp_2021}
\begin{align}\label{eq:Omega}
    \Omega[\{\rho_i\}]
    &=F_{\mathrm{id}}[\{\rho_i\}]+F_{\mathrm{ex}}[\{\rho_i\}]\nn
    &+\sum_i\int\rho_i(\mathbf r)\left[V_i^{\mathrm{ext}}(\mathbf r)-\mu_{i,\mathrm{EC}}\right]\diff\mathbf r,
\end{align}
with the ideal contribution
\begin{align}
    F_{\mathrm{id}}=\sum_i\int\rho_i\left\{\mu_i^0+kT\left[\ln\frac{\rho_i}{\rho^0}-1\right]\right\}\diff\mathbf r.
\end{align}
Here $\mu_i^0$ is the standard chemical potential and $\rho^0$ the corresponding reference concentration.
The intrinsic excess functional $F_{\mathrm{ex}}$ depends only on the mobile-ion densities and on the ion--ion interaction model.
The prescribed one-body potential is $V_i^{\mathrm{ext}}=z_i e\Phi_{\mathrm{fix}}+U_i$\, where $-\varepsilon\nabla^2\Phi_{\mathrm{fix}}=\rho_{\mathrm{fix}}$, $\rho_{\mathrm{fix}}$ is the density of fixed charges, and $U_i$ denotes any non-electrostatic external potential.
In the ion-accessible region considered below, $U_i=0$.
A variation of $\Omega$ with respect to $\rho_i(\mathbf r)$ gives
\begin{subequations}
\begin{align}\label{eq:muEC-reference}
    \mu_{i,\mathrm{EC}}
    &=\underbrace{\mu_i^0+kT\ln\frac{\rho_i(\mathbf r)}{\rho^0}}_{\mu_{i,\mathrm{ID}}}
    +\mu_{i,\mathrm{ex}}^{\mathrm{int}}(\mathbf r)+V_i^{\mathrm{ext}}(\mathbf r),\\
    \mu_{i,\mathrm{ex}}^{\mathrm{int}}&=\frac{\delta F_{\mathrm{ex}}}{\delta\rho_i}.
\end{align}
\end{subequations}
At equilibrium, $\mu_{i,\mathrm{EC}}$ is spatially constant for each mobile species, although its individual contributions generally vary with position.
I choose the bulk reservoir as the zero of the total electrostatic potential. With the mobile-ion Coulomb kernel fixed, a change of zero $\Phi_{\mathrm{fix}}\mapsto\Phi_{\mathrm{fix}}+C$ shifts both $V_i^{\mathrm{ext}}$ and the reservoir $\mu_{i,\mathrm{EC}}$ by $z_i eC$. Their difference in \cref{eq:Omega}, the equilibrium densities, and $\mu_{i,\mathrm{ex}}^{\mathrm{int}}$ are invariant.

A common decomposition of the intrinsic excess functional is
\begin{align}\label{eq:excess-functional}
    F_{\mathrm{ex}}=F_{\mathrm C}^{\mathrm{MF}}+F_{\mathrm{HS}}+F_{\mathrm{SC}},
\end{align}
where $F_{\mathrm{HS}}$ is the intrinsic excess functional of the uncharged hard-sphere mixture with the same diameters, evaluated at the same density profiles and temperature. Fundamental measure theory provides an approximation to this reference functional~\cite{rosenfeld_prl_1989}.
The mean-field Coulomb functional, in which the average ionic charge densities interact through the Coulomb kernel, is
\begin{align}\label{eq:FCMF}
    F_{\mathrm C}^{\mathrm{MF}}=\frac12\iint\frac{\rho_{\mathrm c}(\mathbf r)\rho_{\mathrm c}(\mathbf r')}{4\pi\varepsilon|\mathbf r-\mathbf r'|}\diff\mathbf r\diff\mathbf r',
    \qquad
    \rho_{\mathrm c}=\sum_iz_ie\rho_i.
\end{align}
Its functional derivative is $\delta F_{\mathrm C}^{\mathrm{MF}}/\delta\rho_i=z_ie\Phi_{\mathrm{ion}}$, where $-\varepsilon\nabla^2\Phi_{\mathrm{ion}}=\rho_{\mathrm c}$ is the potential generated by the mobile ions.
The total average potential $\Phi=\Phi_{\mathrm{fix}}+\Phi_{\mathrm{ion}}$ then satisfies
\begin{align}\label{eq:Poisson-reference}
    -\varepsilon\nabla^2\Phi(\mathbf r)=\rho_{\mathrm{fix}}(\mathbf r)+\sum_i z_i e\rho_i(\mathbf r).
\end{align}
This equation also holds when the ionic densities are obtained from a correlated particle simulation.
Poisson's equation therefore does not itself define the mean-field approximation; the mean-field character lies in the choice of $F_{\mathrm C}^{\mathrm{MF}}$.
The remainder $F_{\mathrm{SC}}$ contains the electrostatic contribution beyond-mean-field.
Collecting terms,
\begin{subequations}
\begin{align}\label{eq:mu-components}
    \mu_{i,\mathrm{ex}}^{\mathrm{int}}&=z_ie\Phi_{\mathrm{ion}}+\mu_{i,\mathrm{HS}}+\mu_{i,\mathrm{SC}},\\
    \mu_{i,\mathrm{HS}}&=\frac{\delta F_{\mathrm{HS}}}{\delta\rho_i},\\
    \mu_{i,\mathrm{SC}}&=\frac{\delta F_{\mathrm{SC}}}{\delta\rho_i},
\end{align}
\end{subequations}
The part of the electrochemical potential beyond the ideal contribution is $\mu_{i,\mathrm{EX}}\equiv\mu_{i,\mathrm{EC}}-\mu_{i,\mathrm{ID}}$. It obeys
\begin{align}
    \mu_{i,\mathrm{EX}}
    &=V_i^{\mathrm{ext}}+\mu_{i,\mathrm{ex}}^{\mathrm{int}}\nn
    &=U_i+z_i e\Phi+\mu_{i,\mathrm{HS}}+\mu_{i,\mathrm{SC}}.\label{eq:muEX}
\end{align}
The term ``screening contribution'' (SC) is used here for the residual electrostatic chemical potential~\cite{gillespie_entropy_2020}, rather than for electrostatic screening in general, which already occurs within PB theory.
The screening contribution can also be called the beyond-mean-field electrostatic contribution.
The distinction between $\mu_{i,\mathrm{ex}}^{\mathrm{int}}$ and $\mu_{i,\mathrm{EX}}$ matters in the following: Only the former is the functional derivative of $F_{\mathrm{ex}}$ and is related to the direct correlation function, whereas the latter also contains the potential of the fixed charge.
Some authors use ``excess'' for the residual contribution after the average electrostatic term has been separated~\cite{hoffmann_langmuir_2013,desouza_jpcc_2020}; comparisons between conventions therefore require specifying both the thermodynamic reference and the treatment of external fields.
Likewise, an excess contribution associated with non-ideal mixing is defined relative to a chosen ideal-mixture reference.

At fixed temperature and for specified interactions, density profiles and ideal reference, the intrinsic excess free energy is fixed. Bulk activity measurements determine the stoichiometric combination of ionic excess chemical potentials for an electrically neutral salt through its mean ionic activity coefficient. Assigning separate experimental single-ion values requires an additional convention.

With the Coulomb term in \cref{eq:FCMF} and the hard-sphere reference specified above, the remainder $F_{\mathrm{SC}}=F_{\mathrm{ex}}-F_{\mathrm C}^{\mathrm{MF}}-F_{\mathrm{HS}}$ is uniquely defined. Choosing a different reference shifts the corresponding contribution between the reference and residual chemical potentials while preserving $\delta F_{\mathrm{ex}}/\delta\rho_i$. 
The residual can be expressed in terms of pair structure by charging the reference fluid.
Along the charging path $u_{ij}^{\xi}=u_{ij}^{\mathrm{HS}}+\xi u_{ij}^{\mathrm C}$, with $0\leq\xi\leq1$, the one-body densities are held fixed. Writing $g_{ij}^{\xi}$ for the pair distribution at each coupling gives
\begin{align}\label{eq:charging}
    & F_{\mathrm{ex}}-F_{\mathrm{HS}}\nn
    &=\int_0^1\!\diff\xi\;\frac12\sum_{ij}\iint u_{ij}^{\mathrm C}(\mathbf r,\mathbf r')\rho_i(\mathbf r)\rho_j(\mathbf r')g_{ij}^{\xi}(\mathbf r,\mathbf r')\diff\mathbf r\diff\mathbf r'.
\end{align}
Using the total correlation function, $g_{ij}^\xi=1+h_{ij}^\xi$, the term with $1$ is $F_{\mathrm C}^{\mathrm{MF}}$, and it follows that
\begin{align}\label{eq:FSC-charging}
    F_{\mathrm{SC}}=\int_0^1\!\diff\xi\;\frac12\sum_{ij}\iint u_{ij}^{\mathrm C}\rho_i\rho_j\,h_{ij}^{\xi}\diff\mathbf r\diff\mathbf r'.
\end{align}
\Cref{eq:FSC-charging} is a residual free energy obtained by integrating over the charging path. Inside the hard core, $h_{ij}^{\xi}=-1$ cancels the contribution from the mean Coulomb term at those separations.
Replacing $g_{ij}^{\xi}$ by $1$ in the Coulomb charging integral gives $F_{\mathrm C}^{\mathrm{MF}}$.
In the dilute limit $\kappa d\to0$, where the hard core can be neglected, the linearized Debye--H\"uckel form $h_{ij}^{\xi}(r)\simeq-\beta\xi u_{ij}^{\mathrm C}(r)\exp(-\sqrt{\xi}\kappa r)$ can be used at all separations.
This form is not a valid pair distribution at short range, since $g_{ij}^{\xi}$ becomes negative for like charges, but the charging integral converges and gives the leading dilute bulk term $F_{\mathrm{corr}}^{\mathrm{DH}}/V=-kT\kappa^3/(12\pi)$.
Differentiation with respect to $\rho_i$ yields
\begin{align}\label{eq:muDH}
    \mu_{i,\mathrm{SC}}^{\mathrm{DH}}=-\frac{z_i^2e^2\kappa}{8\pi\varepsilon}.
\end{align}
This illustrates how a correlation contribution to thermodynamics can remain nonzero even when the average bulk electrostatic potential is chosen as zero.

The first member of the equilibrium BBGKY hierarchy, the Yvon--Born--Green (YBG) equation, gives the local force balance~\cite{hansen2013theory},
\begin{align}\label{eq:YBG}
    kT\nabla\rho_i(\mathbf r)&=-\rho_i(\mathbf r)\nabla V_i^{\mathrm{ext}}(\mathbf r)\nn
    &-\sum_j\int\rho_i(\mathbf r)\rho_j(\mathbf r')\,g_{ij}(\mathbf r,\mathbf r')\,\nabla_{\mathbf r}u_{ij}(\mathbf r,\mathbf r')\diff\mathbf r',
\end{align}
and it is the force-balance counterpart of $\nabla\mu_{i,\mathrm{EC}}=0$ with \cref{eq:muEC-reference}.
Splitting $g_{ij}=1+h_{ij}$ in the Coulomb part of \cref{eq:YBG} gives the mean force density $-z_i e\rho_i\nabla\Phi_{\mathrm{ion}}$. After subtracting this term, the remaining internal force density is
\begin{align}
    -\rho_i\nabla(\mu_{i,\mathrm{HS}}+\mu_{i,\mathrm{SC}})
    &=\mathbf f_i^{\mathrm{contact}}\nn
    &\quad-\rho_i\sum_j\int \rho_j(\mathbf r')\,
    h_{ij}\nabla_{\mathbf r}u_{ij}^{\mathrm C}\diff\mathbf r'.\label{eq:corr-force}
\end{align}
The hard-core force density $\mathbf f_i^{\mathrm{contact}}$ depends on the full charged-fluid pair density at contact.
The reference $\mu_{i,\mathrm{HS}}$ is defined by a hard-sphere functional.
For point ions, factorizing $\rho_{ij}^{(2)}=\rho_i\rho_j$ in the first YBG equation yields the PB theory.
At a planar hard wall the YBG force balance also yields exact contact relations~\cite{holovko_badiali_contact_2005}.

The second equilibrium hierarchy equation couples the pair density to the triplet density.
Kirkwood superposition approximates $g^{(3)}_{ijk}$ by $g_{ij}g_{ik}g_{jk}$ and thereby closes the pair equation for specified interactions~\cite{hansen2013theory}.
The mean spherical (MSA) and hypernetted-chain (HNC) approximations discussed below instead supply a relation between the direct and total pair correlation functions in the Ornstein--Zernike framework.
Changing the physical charge distribution of an ion changes its interaction with other ions.
BSK theory, on the other hand, prescribes a correction at the level of the coarse-grained electrostatic functional.
Both choices need to be distinguished from choosing a closure for a fixed microscopic interaction.

The connection between chemical potentials and fluid structure follows from functional derivatives of the intrinsic $F_{\mathrm{ex}}$.
The one- and two-body direct correlation functions are defined by~\cite{hansen2013theory}
\begin{align}\label{eq:direct-correlations}
    c_i^{(1)}(\mathbf r;[\{\rho_i\}])&=-\beta\frac{\delta F_{\mathrm{ex}}}{\delta\rho_i(\mathbf r)},
    \\
    c_{ij}^{(2)}(\mathbf r,\mathbf r';[\{\rho_i\}])&=\frac{\delta c_i^{(1)}(\mathbf r)}{\delta\rho_j(\mathbf r')}
    =-\beta\frac{\delta^2F_{\mathrm{ex}}}{\delta\rho_i(\mathbf r)\delta\rho_j(\mathbf r')},
\end{align}
where $\beta=(kT)^{-1}$.
Thus $c_i^{(1)}$ is directly related to the intrinsic excess chemical potential, $\mu_{i,\mathrm{ex}}^{\mathrm{int}}=-kT\,c_i^{(1)}$.
The function $c_{ij}^{(2)}$ describes the response of $\mu_{i,\mathrm{ex}}^{\mathrm{int}}$ to a change in density.
Although DFT uses one-body densities as its basic variables, its free-energy functional encodes pair and higher-order correlations.

Retaining only the mean-field Coulomb contribution ($F_{\mathrm{ex}}=F_{\mathrm C}^{\mathrm{MF}}$, i.e.\ $\mu_{i,\mathrm{SC}}=\mu_{i,\mathrm{HS}}=0$), the second derivative of \cref{eq:FCMF} gives
\begin{align}
    c_{ij}^{(2),\mathrm{MF}}(\mathbf r,\mathbf r')=-\beta\frac{z_i z_j e^2}{4\pi\varepsilon|\mathbf r-\mathbf r'|}.
\end{align}
Using this direct correlation function in the Ornstein--Zernike (OZ) equation gives the random-phase approximation (RPA)~\cite{hansen2013theory} and, in the dilute weak-coupling regime, the Debye--H\"uckel pair correlations.

For a homogeneous mixture, the Fourier-space OZ relation is
\begin{align}\label{eq:OZ-mixture}
    \widehat h_{ij}(q)=\widehat c^{(2)}_{ij}(q)
    +\sum_m\rho_{0,m}\widehat c^{(2)}_{im}(q)\widehat h_{mj}(q),
\end{align}
where the hats denote Fourier-transformed variables.
A closure supplies a second relation between $h_{ij}$ and $c_{ij}^{(2)}$ for specified pair interactions (such as hard sphere plus Coulomb)~\cite{hansen2013theory}.
For charged hard spheres of contact distance $d_{ij}$, both the MSA and the HNC closures enforce $g_{ij}(r)=0$ for $r<d_{ij}$.
Outside the core, MSA sets $c_{ij}^{(2)}=-\beta u_{ij}^{\mathrm C}$, while HNC sets $g_{ij}=\exp[-\beta u_{ij}+h_{ij}-c_{ij}^{(2)}]$.
The Coulomb-only RPA derived above extends the Coulomb form to all separations and lacks the hard-core constraint.
At higher concentrations or larger valences, simulations of the same primitive model provide species-resolved tests of either closure.
Pair distributions along the charging path give the electrostatic free energy through \cref{eq:charging}.

Thus, nontrivial pair correlations can be obtained from the response of a mean-field functional even when no residual electrostatic contribution is included in its chemical potentials.
More generally, the vanishing of an excess or residual chemical potential at one particular state does not imply the absence of correlations.
In bulk, a negative electrostatic contribution can cancel the positive hard-sphere contribution, giving a vanishing total excess chemical potential despite nonzero correlations.
A statement about the magnitude of $\mu_{i,\mathrm{SC}}$ therefore requires specifying the hard-sphere and Coulomb references.

Does a nonzero $\mu_{i,\mathrm{SC}}$ provide a measure of how strongly correlated a system is?
It quantifies the residual electrostatic contribution to the chemical potential relative to a stated reference and can provide a useful comparison between related systems.
For example, at the same temperature, permittivity, ionic diameters, and salt number density, a 2:2 electrolyte has stronger Coulomb coupling than a 1:1 electrolyte, and \cref{eq:muDH} predicts a more negative $\mu_{i,\mathrm{SC}}$, reflecting a larger correlation contribution.
However, $\mu_{i,\mathrm{SC}}$ is not a universal measure of statistical correlation strength.
Its value depends on the decomposition convention, and setting $\mu_{i,\mathrm{SC}}=0$ within an approximation (such as PB) expresses the omission of this thermodynamic contribution, rather than demonstrating that the underlying electrolyte is uncorrelated.
Even when $\mu_{i,\mathrm{SC}}$ vanishes at a particular state without being neglected, its density derivatives need not vanish.

Although the discussion above concerns equilibrium thermodynamics, these chemical-potential contributions can also enter transport descriptions through a local-equilibrium approximation.
Using a continuum transport equation does not require neglecting the residual chemical potential.
In NP+LEMC, local equilibrium Monte Carlo sampling relates electrochemical potentials to ionic densities~\cite{matejczyk_jcp_2017,fertig_pccp_2020}.
The kinetic input to the Nernst--Planck flux law is the diffusion coefficient profile $D_i(\mathbf r)$ per species (neglecting cross-correlations between ionic fluxes), which can be fitted to transport data, either using molecular dynamics or experiments, see Ref.~\cite{valisko_jcp_2019} for more details.

DFT offers another route to ionic thermodynamics and EDL structure~\cite{gillespie_jpcm_2005,cats_jcp_2023}.
Its practical accuracy depends on approximations to the excess or the screening free-energy functional.
For counterions, Levin approximates the local correlation free-energy density by that of a homogeneous one-component plasma at the local counterion density, with a uniform neutralizing background~\cite{levin_rpp_2002}.
Several electrostatic functionals have been developed and assessed against particle simulations~\cite{gillespie_jpcm_2002,gillespie_jpcm_2005,cats_jcp_2021}.
H\"artel~\cite{hartel_jpcm_2017} reviews their applications and limitations in EDL modeling.
For homogeneous electrolytes, the Mean Countershell Approximation of Gillespie et al.~\cite{gillespie_jcp_2021} improves the screening contribution to the chemical potential by including interactions between ionic screening clouds.
Bui and Cox~\cite{bui_prl_2025} developed a machine-learning approach that learns one-body direct correlation functionals for a short-range mimic system from grand canonical simulation data, while incorporating long-range electrostatic interactions through local molecular field theory.
Their tests include bulk thermodynamics and confined double layers, with size-asymmetric and multivalent ionic models.
The approach therefore combines a learned description of short-range correlations with a mean-field treatment of the remaining long-range interactions.

Furthermore, Bui et al.~\cite{bui_arxiv_2026} used direct correlation functions obtained from neural DFT to locate the leading poles of the bulk Ornstein--Zernike equations.
They found that attractive solvent interactions can make a monotonic number-density mode dominate the long-range decay of the pair correlations.
The decay length of charge correlations also showed different concentration dependences across the ionic models studied.

\Cref{tab:model-comparison} summarizes the approaches discussed in this work, distinguishing the underlying physical model, the statistical approximation employed, and the manner in which electrostatic correlations enter the description.

\begin{table*}[t]
\caption{Comparison of theoretical and simulation approaches to
electrostatic correlations in electrolytes.}
\label{tab:model-comparison}
\centering
\small
\setlength{\tabcolsep}{5pt}
\renewcommand{\arraystretch}{1.3}
\begin{tabular}{@{}p{0.17\textwidth}
                   p{0.23\textwidth}
                   p{0.23\textwidth}
                   p{0.29\textwidth}@{}}
\hline\hline
Approach & Physical model & Statistical treatment
& Treatment of electrostatic correlations \\
\hline

Poisson--Boltzmann (PB)
& Point ions in a dielectric continuum
& Mean-field approximation
& No explicit correlation contribution to the free energy \\

Debye--H\"uckel (DH)
& Dilute electrolyte in a dielectric continuum
& Linearized PB response around a tagged ion
& Screened pair correlations and leading-order electrostatic correlation free energy. \\

Statistical field-theory
& Coulomb fluid
& Effective fields and Gaussian fluctuations around the saddle point
& Perturbative correlation corrections to the free energy
  and ionic structure. \\

Bazant--Storey--Kornyshev (BSK)
& Effective gradient-expanded electrostatic functional, point ions
& Mean-field approximation
& Phenomenological correction characterized by the correlation length $\ell_{\mathrm{c}}$. \\

Spread-charge models
& Ions with spatially distributed charges
& Mean-field approximation
& Oscillatory screening through modified ion--ion interactions. \\

Modified PB approaches
& Elaborate ion-solvent responses
& Mean-field approximation
& Explicit responses without ionic fluctuation corrections. \\

Integral equation theories (MSA, HNC)
& Specified pair interactions (e.g. hard-sphere + Coulomb)
& Closures of the Ornstein--Zernike equation
& Explicit pair correlation functions and correlation contributions to thermodynamics. \\

Classical density functional theory (DFT)
& Specified microscopic interaction model
& Approximation to the excess free-energy functional
& Correlations incorporated through the functional and its derivatives. \\

Monte Carlo (MC)
& Specified microscopic interaction model
& Statistical sampling of configurations
& Equilibrium correlations sampled explicitly. \\

Molecular dynamics (MD)
& Specified microscopic interaction model
& Numerical integration of equations of motion
& Static and dynamic correlations sampled explicitly. \\

\hline\hline
\end{tabular}
\end{table*}

\section{Conclusion}\label{sec:concl}

Electrostatic correlations cannot be classified solely by whether a theory reproduces phenomena absent from standard PB theory.
Statistical correlations between particles, corrections to mean-field thermodynamics, and modifications of the physical interaction model describe related but distinct aspects of an electrolyte.
Mean-field descriptions can produce nontrivial screening and, with suitable physical ingredients, oscillatory charge profiles.
Conversely, a homogeneous electrolyte can have a nonzero correlation contribution to its thermodynamics despite having no average electric field.
Does this mean that beyond-mean-field methods are not required because we can elaborate the mean-field responses enough to reproduce more complicated charge density profiles?
For a specified microscopic model, elaborating a mean-field description does not automatically recover the correlations omitted by its statistical approximation.
An effective model may reproduce selected consequences of those correlations, but agreement with charge density profiles alone does not establish that it also captures pair structure or correlation contributions to thermodynamics.

Beyond-mean-field treatments are needed when these omitted contributions affect the observables of interest and are not adequately represented by the chosen effective description. The relevant criterion is therefore the model's accuracy and consistency across observables and state points, rather than the complexity of the profiles it can reproduce.
The electrochemical potential also provides a useful framework for comparing these descriptions.
Exact screening constraints on the pair correlations (\cref{sec:DHFT}) and mechanical consistency conditions such as contact relations and stress balance (\cref{sec:elchempot}) provide tests beyond density profiles, although satisfying them is necessary rather than sufficient for accuracy.
For specified interactions and ideal reference, the intrinsic excess chemical potential follows from the full excess functional. Its hard-sphere and residual electrostatic contributions acquire definite values once the hard-sphere reference and mean Coulomb functional are specified.
The direct correlation functions connect the thermodynamic functional to density response and pair structure, while also showing why a vanishing chemical-potential correction at one state does not imply the absence of correlations.

Making these distinctions explicit is what allows theories to be compared meaningfully with each other, with simulation, and with experiment.
An important direction for future research is the determination of the effective correlation length $\ell_{\mathrm{c}}$ from first principles, ideally establishing a connection between this phenomenological parameter and the microscopic structure of the electrolyte.
A related open question is whether existing mean-field descriptions can be extended to simultaneously reproduce local structural properties, such as ionic density profiles, and integrated quantities, such as adsorption and differential capacitance, over a broad range of electrolyte concentrations, ionic valences, ionic sizes, and surface charge densities.
Another actively debated topic is anomalous underscreening in concentrated electrolytes, for which the respective roles of ion–ion and ion–solvent interactions in determining the decay length of electrostatic correlations remain to be fully understood.

\section*{Conflicts of Interest}
There are no conflicts of interest to declare.

\section*{Acknowledgments}
This work was supported by a FRIPRO grant from The Research Council of Norway (Project No. 345079) and the EU's Horizon Europe research and innovation programme under GA No. 101137725 (BatCAT).
I thank Mathijs Janssen for his insightful comments and thank Adrian L. Usler and Nader Nekoubin for the fruitful discussions we had.
I would like to also thank the anonymous reviewers for their comments.

\bibliography{references}
\bibliographystyle{unsrt}

\end{document}